\documentclass[modern]{aastex63eprint}

\usepackage{geometry}

\RequirePackage{graphicx}
\usepackage{amssymb}
\RequirePackage{mathptmx}      % use Times fonts if available on your TeX system
\usepackage{dcolumn}% Align table columns on decimal point
\usepackage{multirow}% For the column merger
\usepackage{mathrsfs}
\usepackage{amsmath}
\begin{document}

\title{Elastic energy and torsional oscillations in strongly magnetized neutron star crusts with superheavy nuclei}

%\correspondingauthor{Bin Hong}
\email{hongbin@nju.edu.cn; zren@tongji.edu.cn}

\author[0000-0002-5738-2850]{Bin Hong}
\affiliation{School of Physics Science and Engineering, Tongji University, Shanghai, 200092, China
}

\author{ZhongZhou Ren}
\affiliation{School of Physics Science and Engineering, Tongji University, Shanghai, 200092, China
}
\affiliation{ Key Laboratory of Advanced Micro-Structure Materials, Ministry of Education, Shanghai, 200092, China}

\begin{abstract}
Superheavy nuclei (SHN) may form a layer near neutron drip in a strongly magnetized neutron star. How much of the outer crust elastic energy capacity resides in this layer, and how does the resulting rigidity profile affect torsional oscillations? Using liquid drop nuclear masses and Landau quantized electron states, we calculate equilibrium sequences with SHN composition (SHN-full) and without it (No-SHN). We apply the same Coulomb crystal elastic law to both sequences and solve for purely elastic torsional modes confined to the outer crust. We find that an SHN layer leads to a substantial elastic energy storage and torsional frequency enhancement. For a $1.4\,M_\odot$ neutron star of radius $12\,\mathrm{km}$ at $4.4\times10^{18}\,\mathrm{G}$, the SHN layer occupies $29.5\%$ of the outer crust thickness but accounts for $66.9\%$ of its elastic energy capacity. The torsional fundamental frequency increases from $f_{20}=81.13\,\mathrm{Hz}$ and $f_{30}=128.28\,\mathrm{Hz}$ to
 $125.10\,\mathrm{Hz}$ and $197.82\,\mathrm{Hz}$, both with about 54.2\% relative enhancement. These results suggest that magnetically induced SHN layers are not merely compositional features, but may affect elastic energy storage and torsional oscillation spectrum.
\end{abstract}


\section{Introduction}
 \label{sec:introduction}

Neutron stars (NSs) provide a natural laboratory for studying how the microscopic properties of dense matter shape stellar structure and dynamics~\cite{Lattimer}. Changes in composition and
particle interactions can alter the equation of state (EOS)~\cite{Oertel2017EOS,ymsq-cfcw} and propagate
into differences in stellar oscillations~\cite{Benhar2004Modes,Hong2024DM} and gravitational
radiation~\cite{Hong2024DM,Hong2025SRC}. In the NS outer crust, nuclear composition also governs the elastic stresses that the star can sustain~\cite{Strohmayer1991}. This connection is
particularly relevant to magnetars, where the strong magnetic field stresses the crust can also
change which nuclei bear that stress to energetic stellar activity. In the magnetar picture, magnetic energy powers persistent emission,
bursts, and giant flares~\cite{Duncan1992,Thompson1995,Thompson1996,Lander2023Flares}.
As the crustal field evolves~\cite{Goldreich1992,Pons2007,Vigano2013,Dehman2023Evolution},
it can load the solid to the point of
failure~\cite{Perna2011,Pons2011,Lander2015,Kojima2022Fracture}. At a given breaking
strain, the shear modulus sets both the failure stress and the elastic
energy that can be stored per unit volume. If failure redistributes mass,
the resulting change in stellar moment of inertia~\cite{Ruderman1969}
can contribute to a timing anomaly, such as an abrupt spin-up or
spin-down~\cite{Kaspi2003,Dib2008,Archibald2013,Dib2014,Younes2023Glitch,Hu2024Glitches}.
The same rigidity also sets the restoring force for crustal shear
oscillations~\cite{Duncan1998,Piro2005}, which have long been considered
in interpreting quasiperiodic oscillations in giant-flare
tails~\cite{Israel2005,Strohmayer2005,Watts2006,Yakovlev2023Zeeman}.

Which nuclei supply that rigidity in a strongly magnetized NS outer crust?
Below neutron drip, nuclei form a Coulomb crystal in a degenerate electron
gas. At each pressure, nuclear masses, electron energies, and lattice
binding determine the equilibrium nuclear composition~\cite{Baym1971,Ruster2006,RocaMaza2008}.
A strong field quantizes electron motion perpendicular to the field,
altering both the nuclear sequence and the neutron
drip density~\cite{LaiShapiro1991,Chamel2012,Mutafchieva2019,Chamel2015MagDrip}. Recent calculations have extended this picture to superheavy
nuclei (SHN).
Sekizawa and Kaba found that extremely neutron-rich SHN with $Z\geq104$ can appear near neutron drip at fields of order
$10^{18}\,\mathrm{G}$~\cite{Sekizawa2023}. Basilico \emph{et al.} subsequently
showed how lattice binding can favor such SHN composition by offsetting
much of the nuclear Coulomb energy at these
strong magnetic fields~\cite{Basilico2025}.

These studies establish a possible SHN
composition whose consequences extend naturally to crustal mechanics, while its
mechanical importance is still unknown. As we know, a large ionic charge can raise the local shear modulus, but the energy
stored at a given strain depends on the integral of that modulus over
the layer. The layer moment of inertia weights the mass distribution
differently. Previous calculations have shown that electron quantization
can shift crustal torsional frequencies~\cite{Cheung2024}. For a crust
that admits the appearance of SHN layer, the question is thus how strongly this layer concentrates
elastic energy and inertia, and how affect the outer crust torsional oscillations.

We address these questions for a representative NS with mass $1.4M_\odot$ and radius $12\,\mathrm{km}$ under 50 logarithmically spaced magnetic field strengths from $1.0\times10^{16}\mathrm{G}$ to $4.4\times10^{18}\mathrm{G}$ . Starting from equilibrium sequences
calculated with a liquid-drop mass model~\cite{Basilico2025}, we determine the local failure
stress and the contributions of the SHN layer
to the outer crust elastic energy capacity and moment of inertia. We then
compare the whole outer crust with a No-SHN reference that omits lattice
terms from equilibrium and therefore without SHN composition.
We calculate purely elastic torsional modes confined to the outer crust
in the relativistic Cowling approximation. We find that the SHN layer accounts for a substantial fraction of
the outer crust elastic energy capacity and also predict a higher fundamental torsional mode frequency. These results thus underline the role of possible SHN composition in NS crust dynamical activity.

The paper is organized as follows. Section~\ref{sec:theory} presents the theoretical framework. Section~\ref{sec:results} follows the
formation of the SHN layer and examines its implications for crustal
failure, energy storage, and the confined
torsional spectrum. Section~\ref{sec:summary} summarizes the main findings and
their implications for magnetar crusts.

\section{Theoretical framework}
\label{sec:theory}

\subsection{Equilibrium composition in a quantized magnetic field}
\label{sec:theory_composition}

We consider cold, fully ionized matter with one nuclear species
$(A,Z)$ in each layer. The nuclei form a body-centered-cubic (bcc)
Coulomb lattice in a degenerate electron gas, as in the one-component
description of the nonaccreted outer
crust~\cite{Baym1971,ChamelHaensel2008,Chamel2012}.
Charge neutrality relates the electron, ion, and baryon number
densities through $n_e=Zn_i=(Z/A)n_b$. We take the magnetic field to
be uniform within each composition sequence and include its effect
on electron states explicitly. Nuclear masses follow the
field-independent liquid-drop model used in Ref.~\cite{Basilico2025}.
Direct magnetic changes to nuclear structure have been studied
elsewhere~\cite{PenaArteaga2011,Basilico2015,Jiang2024}. The present
calculation uses fixed nuclear masses to determine the response to
electron quantization and lattice binding.

Writing $x=A^{1/3}$ and $y=Z/A$, the nuclear energy per baryon is
\begin{equation}
\begin{split}
 w_N(A,Z)={}&ym_pc^2+(1-y)m_nc^2-a_v+\frac{a_s}{x}\\
 &+a_cx^2y^2+a_a(1-2y)^2 ,
\end{split}
\label{eq:nuclear_energy}
\end{equation}
where $m_p$ and $m_n$ are the proton and neutron masses. The volume,
surface, Coulomb, and asymmetry coefficients are
$a_v=15.71$, $a_s=17.53$, $a_c=0.71$, and
$a_a=23.37\,\mathrm{MeV}$, respectively. The mass formula
includes these smooth contributions but omits shell and pairing
terms. The nuclear candidate space extends to $Z=180$, and we also
classify nuclei with $Z\geq104$ as SHN~\cite{Sekizawa2023,Basilico2025}.

The magnetic field quantizes electron motion perpendicular to the
field direction~\cite{Lai2001,HardingLai2006}. With $b=B/B_c$, where
$B_c=m_e^2c^3/(e\hbar)=4.414\times10^{13}\,\mathrm{G}$, the electron
energies are
\begin{equation}
 E_\nu^2(p_z)=p_z^2c^2+m_e^2c^4(1+2\nu b).
 \label{eq:landau}
\end{equation}
Here $\nu$ labels the Landau levels, with degeneracy $g_0=1$ and
$g_\nu=2$ for $\nu\geq1$. For an electron chemical potential $\mu_e$,
including the rest energy, define
$\gamma_e=\mu_e/(m_ec^2)$, $q_\nu=1+2\nu b$, and
$x_\nu=(\gamma_e^2-q_\nu)^{1/2}$. The highest occupied level is
$\nu_{\max}=[(\gamma_e^2-1)/(2b)]$. The number density and
pressure then follow from the occupied
states~\cite{Chamel2012,PotekhinChabrier2013}:
\begin{align}
 n_e&=\frac{b}{2\pi^2\lambda_e^3}
       \sum_{\nu=0}^{\nu_{\max}}g_\nu x_\nu ,
       \label{eq:electron_density}\\
 P_e&=\frac{bm_ec^2}{2\pi^2\lambda_e^3}
       \sum_{\nu=0}^{\nu_{\max}}g_\nu q_\nu
       \psi_-\!\left(\frac{x_\nu}{\sqrt{q_\nu}}\right),
       \label{eq:electron_pressure}
\end{align}
where $\lambda_e=\hbar/(m_ec)$ and
$\psi_-(t)=[t(1+t^2)^{1/2}-\ln(t+\sqrt{1+t^2})]/2$.

The Coulomb lattice lowers the energy of the electron--ion
system~\cite{Salpeter1961,Baym1971}. Its contribution per baryon is
\begin{equation}
 w_L=-C_lx^2y^2p,\qquad
 p=\hbar c(3\pi^2n_b)^{1/3},
 \label{eq:lattice_energy}
\end{equation}
with $C_l=3.41\times10^{-3}$ for the adopted bcc lattice. The
$p$ is momentum and expressed in energy units. Because
$w_L\propto n_b^{1/3}$, the lattice pressure is $P_L=n_bw_L/3$.
At fixed pressure and magnetic field, we solve
$P=P_e+P_L$ for each candidate nucleus and minimize the Gibbs free
energy per baryon,
\begin{equation}
 g(A,Z;P,B)=w_N+y\mu_e+\frac43w_L .
 \label{eq:gibbs}
\end{equation}
The composition sequence ends at the neutron drip condition
$\min_{(A,Z)}g=m_nc^2$~\cite{Chamel2015Drip}.

%The neutron drip pressure
%depends on electron quantization~\cite{Chamel2015MagDrip} and the
%nuclear symmetry energy input~\cite{Fantina2016}. We locate this
%pressure by bisection and refine the grid near composition changes
%and rapid density variations.

The nuclear Coulomb and lattice terms in Eq.~(\ref{eq:gibbs}) combine
as $a_c(1-\chi)x^2y^2$, where
\begin{equation}
 \chi=\frac{4C_lp}{3a_c}.
 \label{eq:chi}
\end{equation}
This parameter measures how much the surrounding lattice reduces the
nuclear Coulomb cost~\cite{Basilico2025}. The magnetic field changes
this balance through the density and composition reached at a given
pressure. We compare the SHN-full model with a No-SHN reference. The SHN-full model includes the lattice energy $w_L$ and lattice pressure $P_L$ in the equilibrium calculation.
The No-SHN reference sets $w_L=P_L=0$ in that calculation, and
no nucleus with $Z\geq104$ minimizes the Gibbs energy anywhere in the outer crust. We then apply the same Coulomb-crystal elastic model to both equilibrium sequences. The comparison therefore incorporates the resulting differences in composition, density, and radial structure.

\subsection{Radial structure and local elastic response}
\label{sec:theory_structure}
\label{sec:theory_elastic}

The equilibrium sequence gives the composition and density as
functions of pressure. The stellar pressure profile then determines
the radial extent and mass of each layer~\cite{Hempel2008,Pearson2011}.
We use a static spherical background with metric
\begin{equation}
 ds^2=-e^{2\Phi(r)}c^2dt^2+e^{2\Lambda(r)}dr^2+r^2d\Omega^2,
 \label{eq:metric}
\end{equation}
where $e^{-2\Lambda}=1-2Gm(r)/(rc^2)$. We use the baryon rest-mass
approximation $\rho=m_nn_b$ and define the inertial density
$\rho_{\rm eff}=\rho+P/c^2$. To calculate the spherical background, we take the matter pressure $P$
from the magnetic field-dependent EOS and treat it as isotropic.

The radial profile follows the Tolman--Oppenheimer--Volkoff
equations~\cite{Tolman1939,Oppenheimer1939},
\begin{align}
 \frac{dP}{dr}
 &=-\frac{G(\rho+P/c^2)(m+4\pi r^3P/c^2)}
 {r^2[1-2Gm/(rc^2)]}, \label{eq:tov}\\
 \frac{dm}{dr}&=4\pi r^2\rho,\qquad
 \frac{d\Phi}{dr}=-\frac{1}{\rho c^2+P}\frac{dP}{dr}.
 \label{eq:mass_metric}
\end{align}
We use pressure as the monotonic coordinate for inward integration, the above equations thus becomes
\begin{align}
 \frac{dr}{dP}
 &=-\frac{r^2e^{-2\Lambda}}
 {G(\rho+P/c^2)(m+4\pi r^3P/c^2)}, \label{eq:pressure_radius}\\
 \frac{dm}{dp}&=4\pi r^2\rho\,dr/dP,\qquad
 \frac{d\Phi}{dP}=-\frac{1}{\rho c^2+P}.
 \label{eq:pressure_metric}
\end{align}
We integrate these equations with fourth-order Runge--Kutta steps
from $r=R$, $m=M$, $P=0$, and
$\Phi=\tfrac12\ln[1-2GM/(Rc^2)]$. The stellar parameters for this work focus on $M=1.4M_\odot$ and $R=12\,\mathrm{km}$, integration to the
neutron-drip radius $r_{\rm d}$ gives the coordinate thickness
$\Delta R_{\rm outer}=R-r_{\rm d}$. The inward depth is $z=R-r$,
denoted by $R_{\rm crust}$. The SHN region is
the subset of radial cells with $Z\geq104$.

The composition fixes the ion density $n_i=n_b/A$ and ion-sphere
radius $a_i$. We adopt the zero-temperature, angle-averaged shear
modulus of a bcc Coulomb crystal~\cite{Ogata1990,Strohmayer1991},
\begin{equation}
 \mu=0.1194\,\frac{n_i(Ze)^2}{a_i},\qquad
 a_i=\left(\frac{3}{4\pi n_i}\right)^{1/3},
 \label{eq:shear}
\end{equation}
where $e$ is the electron charge. Since
$\mu\propto Z^2(n_b/A)^{4/3}$, differences in the shear modulus
between the two equilibrium sequences arise from changes in nuclear
charge and ion density.
More detailed treatments could be further refined by including thermal and zero-point ion
motion~\cite{Baiko2011}, electron screening~\cite{Baiko2015,Chugunov2022Screening}, and
self-consistent averaging over crystallites~\cite{Kobyakov2015,Zemlyakov2025Polycrystal}.
Here, we use the angle-averaged
expression Eq.~(\ref{eq:shear}) for both composition
sequences. The corresponding local shear speed is
\begin{equation}
 v_s=\left(\frac{\mu}{\rho_{\rm eff}}\right)^{1/2}.
 \label{eq:shear_speed}
\end{equation}

In the scalar strain convention used here, the shear stress and
stored elastic energy density are
\begin{equation}
 \sigma(u)=\mu u,\qquad
 \mathcal E_{\rm el}(u)=\int_0^u\sigma(u')\,du'
                     =\frac12\mu u^2.
 \label{eq:strain_energy}
\end{equation}
For a breaking strain $u_{\rm break}$, the limiting stress is
$\sigma_{\rm break}=\mu u_{\rm break}$. Equating this stress to
$B_{\rm break}^2/(8\pi)$ defines
\begin{equation}
 B_{\rm break}=\left(8\pi\mu u_{\rm break}\right)^{1/2}.
 \label{eq:bbreak}
\end{equation}
Motivated by molecular dynamics simulations~\cite{Horowitz2009}, we
adopt $u_{\rm break}=0.1$ for both equilibrium sequences so that
differences in $B_{\rm break}$ reflect differences in the shear modulus.
The quantity $B_{\rm break}$ expresses the local failure stress in
magnetic-field units. It is distinct from $B$, which specifies the
equilibrium composition and does not by itself determine the applied
shear stress. The equivalent magnetic failure scale varies as
$\mu^{1/2}u_{\rm break}^{1/2}$, whereas the elastic energy capacity
per unit volume varies as $\mu u_{\rm break}^2$.

\subsection{Elastic energy capacity and layer inertia }
\label{sec:theory_integrated}
We integrate the local profiles over a region $\mathcal R$,
defined as either the whole outer crust or its SHN layer. Integrals
over the SHN layer measure its contribution within the SHN-full model.
The mass and elastic energy capacity of either region are
\begin{align}
 M_{\mathcal R}&=4\pi\int_{\mathcal R}\rho r^2\,dr,
 \label{eq:layer_mass}\\
 E_{{\rm el},\mathcal R}
 &=\frac12u_{\rm break}^2\int_{\mathcal R}\mu\,4\pi r^2\,dr.
 \label{eq:energy}
\end{align}
This capacity assigns the adopted breaking strain to the entire
region. We use the coordinate volume convention $dV=4\pi r^2dr$,
without a proper volume or gravitational redshift factor.

For a cell $j$ with inner and outer radii $r_{j,-}$ and $r_{j,+}$,
we use its exact coordinate volume,
\begin{equation}
 \begin{split}
 \Delta V_j&=\frac{4\pi}{3}(r_{j,+}^3-r_{j,-}^3),\\
 \Delta E_{{\rm el},j}&=\frac12\mu_j u_{\rm break}^2\Delta V_j.
 \end{split}
 \label{eq:cell_energy}
\end{equation}
The mass is accumulated from the change in $m(r)$ across each cell.
Thickness and depth-averaged properties are defined by
\begin{equation}
 \begin{split}
 \Delta R_{\mathcal R}&=\int_{\mathcal R}dr,\\
 \langle X\rangle_{\mathcal R}
 &=\frac{1}{\Delta R_{\mathcal R}}\int_{\mathcal R}X\,dr,
 \end{split}
 \label{eq:depth_average}
\end{equation}
with $X=\mu$ or $v_s$. Numerically, these averages use the cell
widths $\Delta r_j=r_{j,+}-r_{j,-}$ as weights, and these depth averages
characterize the local composition properties.

We estimate the moment of inertia of the same region as
\begin{equation}
 I_{\mathcal R}=\frac{8\pi}{3}\int_{\mathcal R}\rho r^4\,dr.
 \label{eq:layer_inertia}
\end{equation}
The factor $8\pi/3$ follows from the angular integral of the squared
distance to the rotation axis. We evaluate each cell contribution
as $\Delta I_j=(8\pi/3)\rho_j r_j^4\Delta r_j$, where
$r_j=(r_{j,+}+r_{j,-})/2$. The total stellar moment of inertia is
taken from the Lattimer--Schutz fit~\cite{Lattimer2005}
\begin{equation}
 \begin{split}
 I&=0.237\,MR^2(1+4.2\xi+90\xi^4),\\
 \xi&=\frac{M/M_\odot}{R/\mathrm{km}}.
 \end{split}
 \label{eq:total_inertia}
\end{equation}
where $\xi$ uses the mass and radius convention of the fit. We model the layer as a spherical shell to estimate its moment of inertia $I_{\mathcal R}$, the ratio $I_{\mathcal R}/I$ therefore gives the layer share of total moment of inertia.

In the classical starquake picture~\cite{Ruderman1969,Rencoret2021Starquakes}, a redistribution
of crust matter can change the stellar moment of inertia and hence
the spin frequency. For an event that conserves total angular momentum
$(I+\Delta I_{\rm event})(\nu+\Delta\nu)=I\nu$, with $I$ and $\nu$
denoting the pre-event values, the spin change is
\begin{equation}
 \begin{split}
 \frac{\Delta\nu}{\nu}
 &=-\frac{\Delta I_{\rm event}}{I+\Delta I_{\rm event}}
 \simeq-\eta_I\frac{I_{\rm SHN}}{I},\\
 \eta_I&=\frac{\Delta I_{\rm event}}{I_{\rm SHN}},
 \end{split}
 \label{eq:timing}
\end{equation}
where the approximation requires $|\Delta I_{\rm event}|\ll I$.
The fraction $I_{\rm SHN}/I$ therefore provides a structural reference scale for the associated spin change.
The signed factor $\eta_I$ specifies how
much the event changes the moment of inertia relative to that of
the SHN layer.

\subsection{Outer crust torsional oscillations}
\label{sec:theory_modes}
The solid crust supports transverse shear oscillations with
fundamental modes and radial overtones~\cite{Hansen1980,McDermott1988,Yakovlev2023Torsional}.
Their relativistic equations can be expressed in eigenvalue and
variational forms~\cite{Schumaker1983}. We calculate purely elastic
torsional modes in the relativistic Cowling approximation, which
holds the background metric fixed~\cite{Samuelsson2007,Sotani2023Overtones}. Other
magnetized Cowling calculations include an explicit magnetic
restoring force~\cite{Messios2001,Sotani2007}. Here the field changes
the equilibrium matter profiles, while the restoring force remains
purely elastic. In the spherical background, the axisymmetric
displacement can be written as
\begin{equation}
 \xi^\phi(t,r,\theta)
 =Y(r)\frac{1}{\sin\theta}
   \frac{dP_\ell(\cos\theta)}{d\theta}\,e^{i\omega t},
 \label{eq:torsional_displacement}
\end{equation}
where $\xi^\phi$ is the azimuthal coordinate displacement and
$P_\ell$ is a Legendre polynomial. The physical tangential
displacement is $r\sin\theta\,\xi^\phi$. These axial motions have no
radial displacement or first-order density perturbation.

Within each smooth layer, the radial amplitude obeys
\begin{equation}
 \begin{split}
 Y''&+\left(\frac4r+\Phi'-\Lambda'
                    +\frac{\mu'}{\mu}\right)Y'\\
 &+e^{2\Lambda}\left[
       \frac{\rho_{\rm eff}}{\mu}\omega^2e^{-2\Phi}
       -\frac{(\ell-1)(\ell+2)}{r^2}\right]Y=0,
 \end{split}
 \label{eq:torsional_ode}
\end{equation}
where primes denote $d/dr$. Multiplication by
$S=\mu r^4e^{\Phi-\Lambda}$ gives the self-adjoint form used in the
calculation,
\begin{equation}
 -\frac{d}{dr}\left(S\frac{dY}{dr}\right)+QY=\omega^2WY,
 \label{eq:torsional}
\end{equation}
with
\begin{align}
 S&=\mu r^4e^{\Phi-\Lambda},\nonumber\\
 Q&=(\ell-1)(\ell+2)\mu r^2e^{\Phi+\Lambda},\nonumber\\
 W&=\rho_{\rm eff}r^4e^{\Lambda-\Phi}.
 \label{eq:torsional_coefficients}
\end{align}
The coefficients $S$ and $Q$ govern radial and angular shear,
respectively, and $W$ weights the inertia. The equilibrium magnetic field modifies these coefficients through the composition and radial structure. We solve the purely elastic perturbation problem, with zero traction $SY'=0$, at both the surface and neutron drip boundary.
These conditions define modes confined to the outer crust.

We integrate Eq.~(\ref{eq:torsional}) over radial cells of width
$\Delta r_j$. The flux between adjacent cell centers is approximated
by $S_{j+1/2}(Y_{j+1}-Y_j)/(r_{j+1}-r_j)$, with the arithmetic mean
$S_{j+1/2}=(S_j+S_{j+1})/2$. The resulting matrix equation is
\begin{equation}
 \boldsymbol K\boldsymbol y=\omega^2\boldsymbol D\boldsymbol y,
 \qquad D_{jj}=W_j\Delta r_j,
 \label{eq:mode_matrix}
\end{equation}
where $\boldsymbol y$ contains the cell values of $Y$ and
$\boldsymbol D$ is diagonal. Each neighboring pair contributes
$c_{j+1/2}=S_{j+1/2}/(r_{j+1}-r_j)$ to two diagonal entries of
$\boldsymbol K$ and $-c_{j+1/2}$ to the corresponding off-diagonal
entries. We diagonalize the symmetric
matrix $\boldsymbol D^{-1/2}\boldsymbol K\boldsymbol D^{-1/2}$ and
order its positive eigenvalues by radial index $n$. We report
$f_{\ell n}=\omega_{\ell n}/(2\pi)$ for $\ell=2,3$ and $n=0,1,2$,
where $n=0$ is the fundamental. The normalization of $\Phi$ at the
surface makes these frequencies refer to time measured at infinity.

At the same $B$, $M$, and $R$, the shift relative to the No-SHN
reference is
\begin{equation}
 \delta f_{\ell n}=
 \frac{f_{\ell n}^{\rm full}-f_{\ell n}^{\rm ref}}
 {f_{\ell n}^{\rm ref}}\times100\%.
 \label{eq:frequency_shift}
\end{equation}
This comparison includes changes in rigidity, inertial density,
and radial structure throughout the outer crust.

\begin{figure*}[h]
\centering
\includegraphics[width=7in]{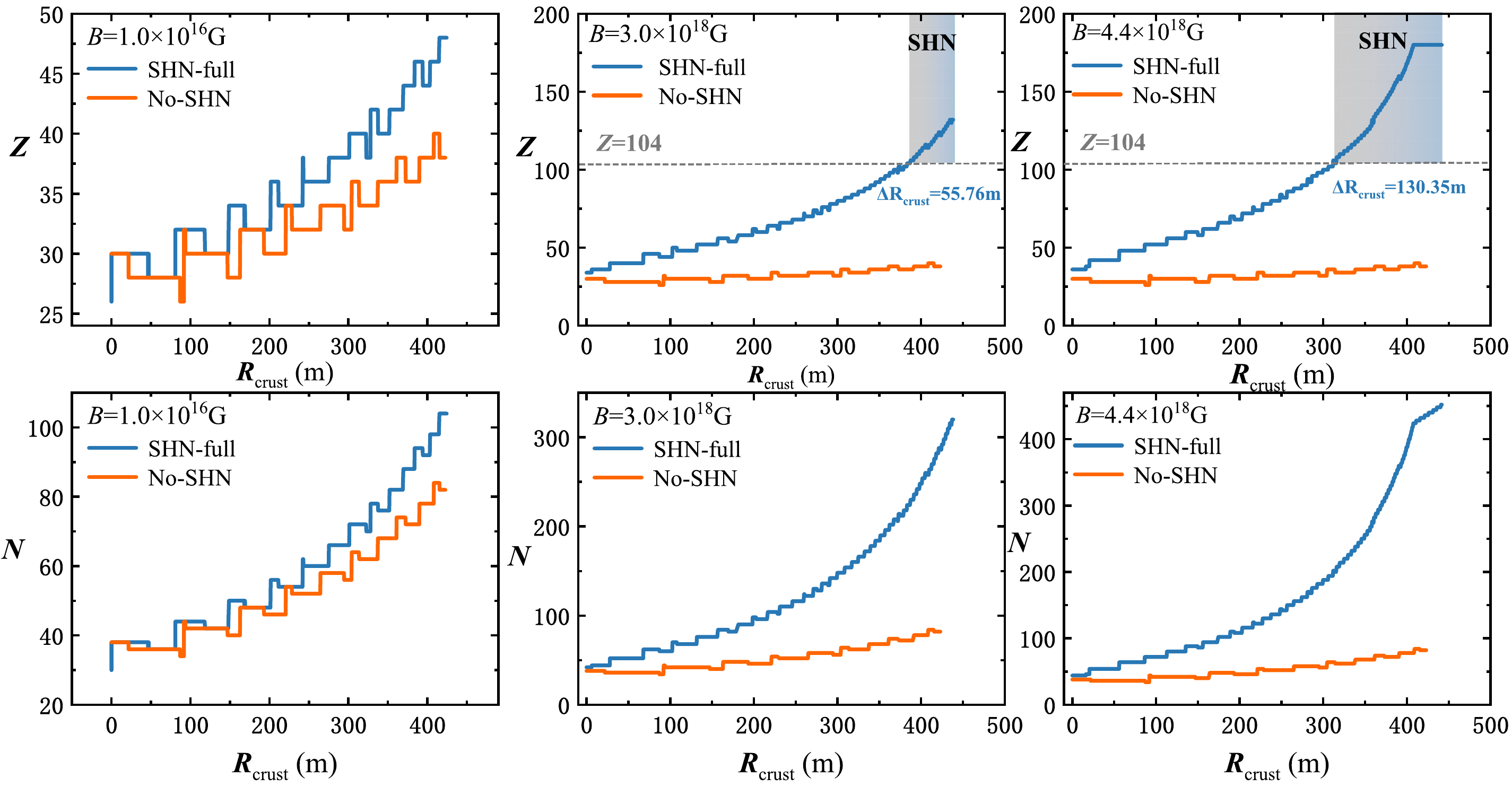}
\caption{Equilibrium proton number $Z$ (upper row) and neutron number $N=A-Z$ (lower
row) versus inward depth $R_{\rm crust}=R-r$. Columns show $B=1.0\times10^{16}$,
$3.0\times10^{18}$, and $4.4\times10^{18}\,\mathrm{G}$ from left to right.
Blue curves show the SHN-full model. Orange curves show the No-SHN reference,
which omits lattice terms from equilibrium and therefore without SHN composition for comparison. Dashed lines mark $Z=104$.
Shading identifies SHN layers, with their thicknesses $\Delta R_{\rm crust}$.}
\label{fig:composition_depth}
\end{figure*}
\begin{figure*}[h]
\centering
\includegraphics[width=7.2in]{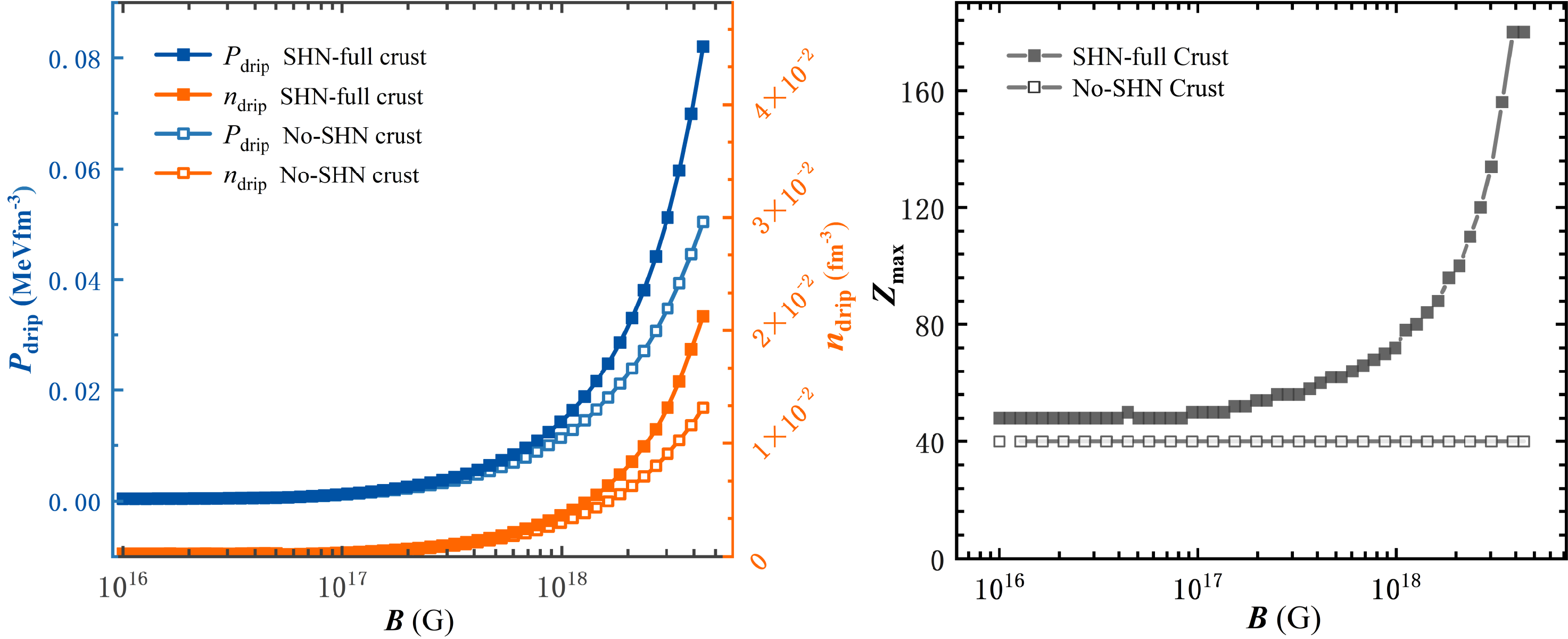}
\caption{Neutron drip properties and maximum nuclear charge versus magnetic fields.
The left panel shows $P_{\rm drip}$ in blue lines on the left axis and $n_{\rm
drip}$ in orange lines on the right axis. The right panel shows $Z_{\max}$. The filled
and open squares denote the SHN-full model and No-SHN
reference.}
\label{fig:drip_charge}
\end{figure*}
\begin{figure*}[ht]
\centering
\includegraphics[width=7.3in]{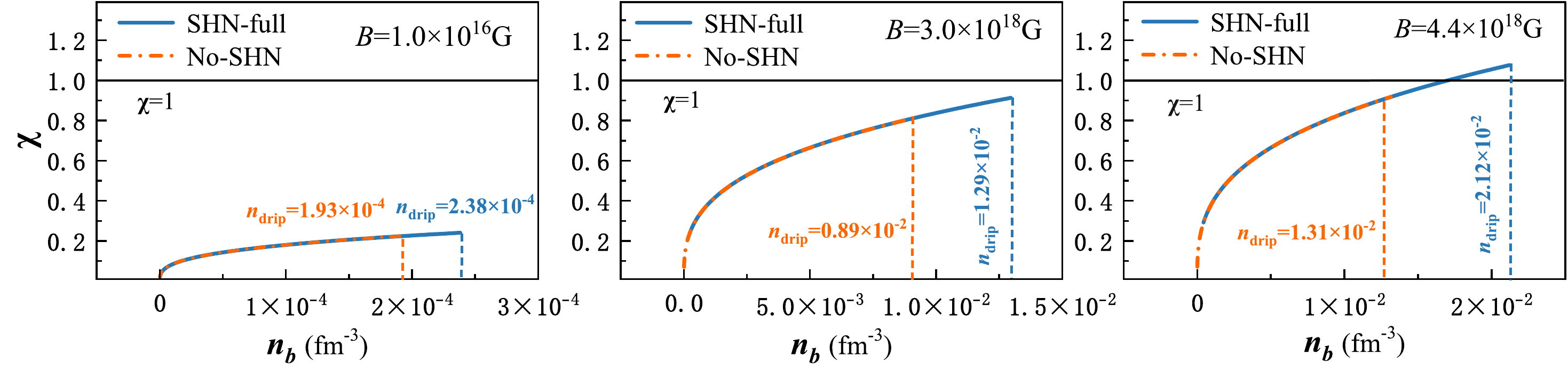}
\caption{Lattice--Coulomb competition parameter $\chi=4C_lp/(3a_c)$ versus baryon
density, with $p=\hbar c(3\pi^2n_b)^{1/3}$. Panels show $B=1.0\times10^{16}$,
$3.0\times10^{18}$, and $4.4\times10^{18}\,\mathrm{G}$ from left to right.
Blue solid and orange dash-dotted curves represent the SHN-full model and
No-SHN reference. Vertical dashed lines mark their neutron drip endpoints.
At $\chi=1$, the lattice cancels the nuclear Coulomb coefficient in the
Gibbs energy. For the No-SHN reference, $\chi$ is diagnostic because lattice terms
are omitted from equilibrium.}
\label{fig:lattice_competition}
\end{figure*}

\section{Results and discussion}
\label{sec:results}
In this work, we classify the nuclei with $Z\geq104$ as SHN~\cite{Sekizawa2023,Basilico2025}.  We first establish where SHN form and how the magnetic field strength changes the SHN composition available to support shear. We then connect
the local rigidity to failure stress, energy storage, and layer inertia,
before examining the resulting torsional oscillations. All models considered in a representative NS with $M=1.4M_\odot$ and $R=12\,\mathrm{km}$ and adopt a breaking strain of $u_{\rm break}=0.1$ for failure stresses and energy storage capacities calculations.

\subsection{Composition of the SHN layer}
\label{sec:composition}
Fig.~\ref{fig:composition_depth} locates the equilibrium nucleus sequence composition within
the outer crust at three representative magnetic fields. At
$1.0\times10^{16}\,\mathrm{G}$, both models remain below the SHN threshold,
and the lattice contribution produces relatively modest changes in
$Z$ and $N$.  At $3.0\times10^{18}$, the SHN-full model develops an SHN layer
$55.76\,\mathrm{m}$ thickness near neutron drip. At $4.4\times10^{18}\,\mathrm{G}$ it extends to
$130.35\,\mathrm{m}$, with the deepest nucleus in this
field having $Z=180$ and $N=452$, whereas the No-SHN reference contains only
ordinary nuclei down to its own neutron drip boundary.

To further quantify the differences in crustal properties between the two models, Fig.~\ref{fig:drip_charge} shows the neutron drip pressure and its corresponding density, together with the maximum nuclear charge $Z_{\max}$, as functions of magnetic field strength ranges. In both models, the neutron drip pressure and density change little at the lowest fields but increase sharply toward the upper end.  At
$4.4\times10^{18}\,\mathrm{G}$ the SHN-full model yields
$P_{\rm drip}=8.20\times10^{-2}\,\mathrm{MeV\,fm^{-3}}$ and
$n_{\rm drip}=2.12\times10^{-2}\,\mathrm{fm^{-3}}$, exceeding the corresponding No-SHN values by $63\%$ and $61\%$, respectively. Across the same field range, $Z_{\max}$ increases from 48 to 180 in the SHN-full model, whereas it remains fixed at 40 in the No-SHN reference.
\begin{figure*}[ht]
\centering
\includegraphics[width=6.5in]{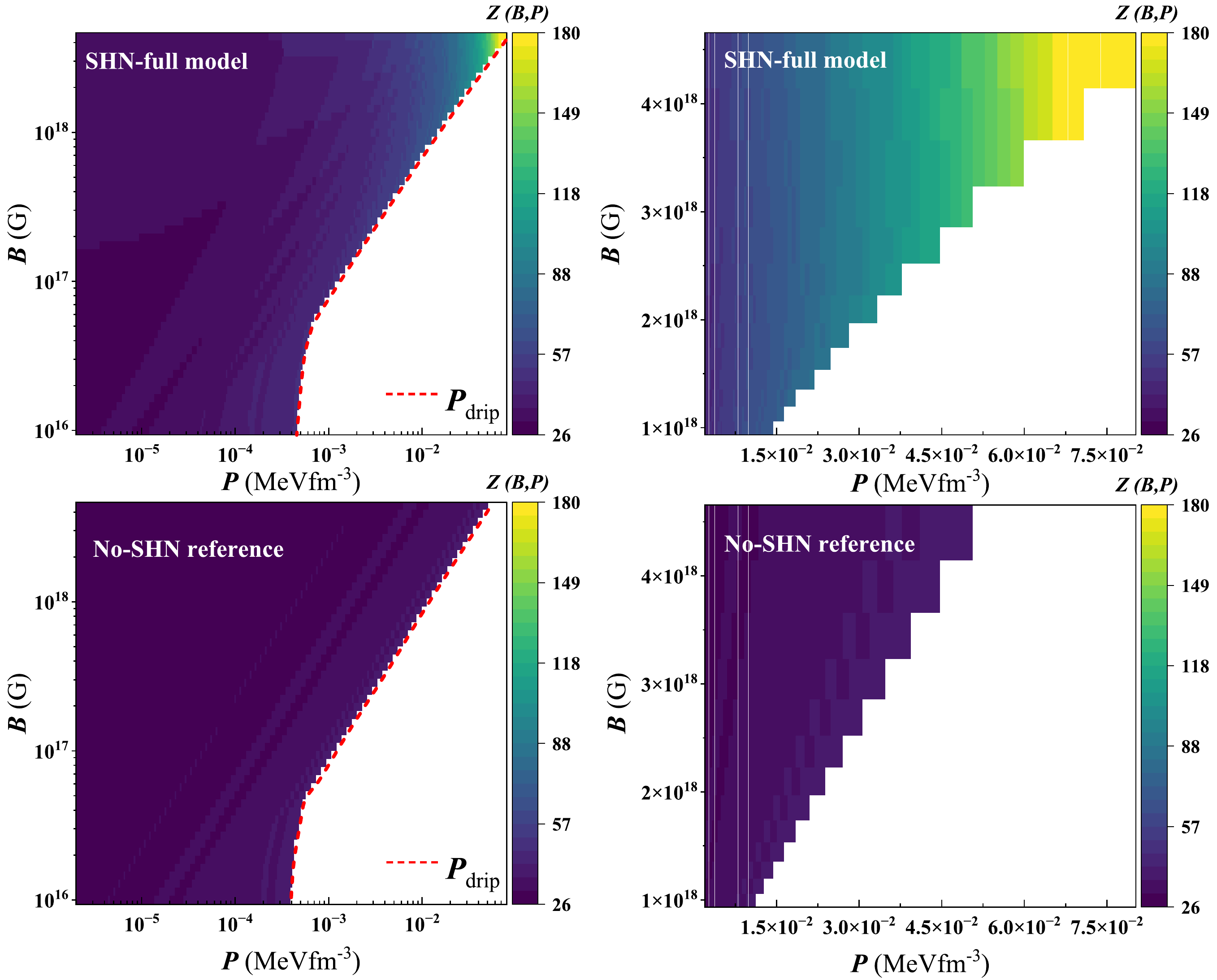}
\caption{Equilibrium charge $Z$ in the pressure--magnetic field plane. Rows show the
SHN-full model (top) and No-SHN reference (bottom).
Left panels use logarithmic axes and right panels enlarge the high magnetic field region
on linear axes. Red dashed curves mark $P_{\rm drip}(B)$ in the left panels.}
\label{fig:charge_map}
\end{figure*}
\begin{figure*}[h]
\centering
\includegraphics[width=6.5in]{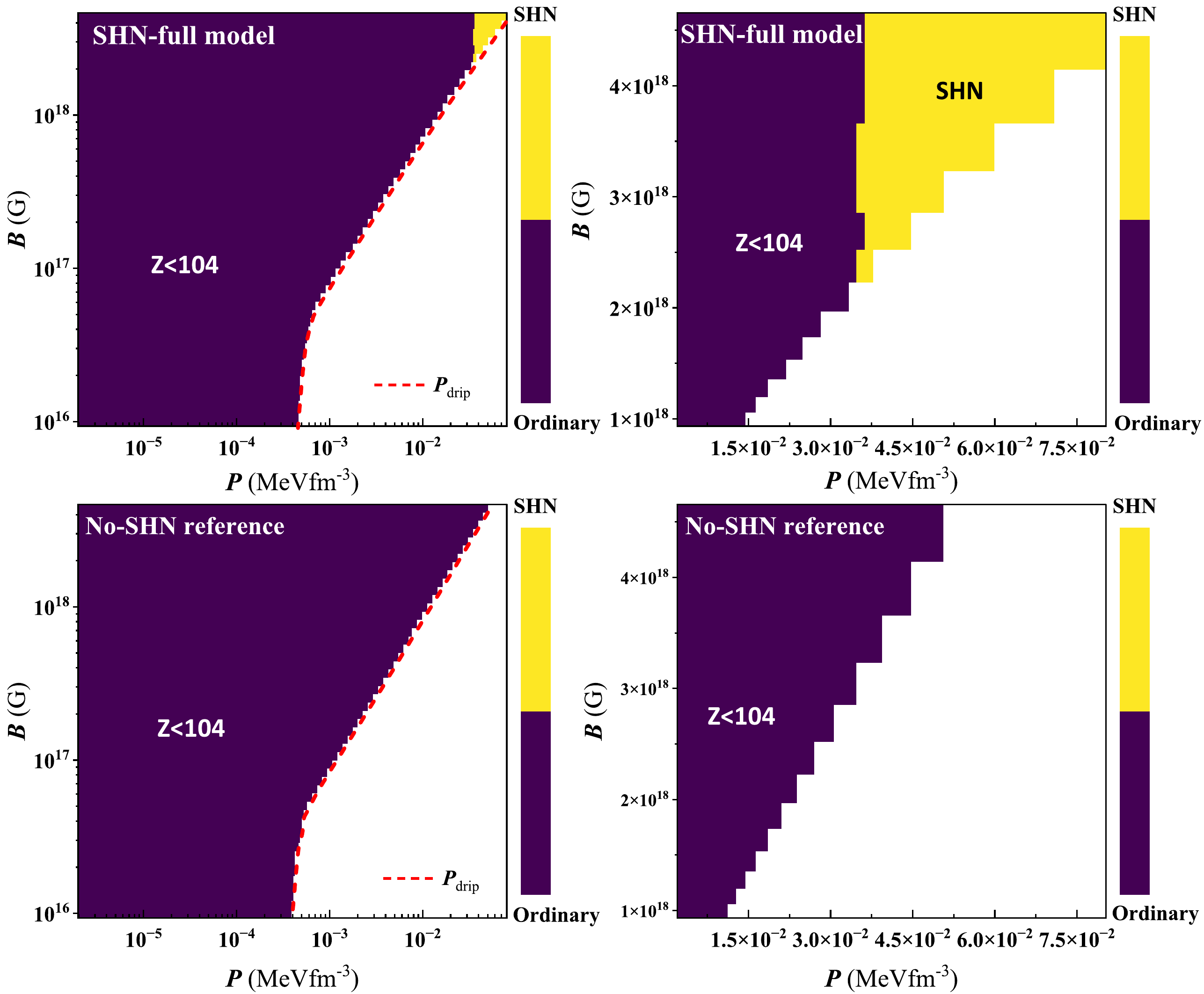}
\caption{SHN region in the pressure--magnetic field plane. Yellow marks SHN with $Z\geq104$,
and purple marks ordinary nuclei with $Z<104$. Rows show the full model (top) and No-SHN
reference (bottom). }
\label{fig:shn_domain}
\end{figure*}
\begin{table*}[ht]
\setlength{\tabcolsep}{4pt}
\small
\caption{Outer crust properties at $B=4.4\times10^{18}\,\mathrm{G}$, $M=1.4M_\odot$
and $R=12\,\mathrm{km}$. The SHN layer is the $Z\geq104$ subset of the SHN-full
model. SHN-full/No-SHN compares the whole outer crust. SHN/SHN-full
gives the corresponding SHN layer to SHN-full ratio. Energy capacities use $u_{\rm break}=0.1$.}
\label{tab:budget_comparison}
% Spread the six columns across the full text width.
\centering
\begin{tabular*}{\linewidth}{@{\extracolsep{\fill}}lrrrrr@{}}
 \hline
 \hline
Quantity & \shortstack{SHN-full} & \shortstack{No-SHN } & SHN layer & SHN-full/No-SHN & \shortstack{SHN/SHN-full}\\
\hline
$\Delta R\;(\mathrm{m})$ & 441.7 & 423.2 & 130.35 & 1.044 & 0.295\\
$M_{\rm layer}\;(10^{30}\,\mathrm{g})$ & 10.74 & 6.629 & 5.915 & 1.620 & 0.551\\
$\langle\mu\rangle\;(10^{30}\,\mathrm{dyn\,cm^{-2}})$
 & 4.662 & 1.258 & 10.67 & 3.704 & 2.289\\
$E_{\rm el}\;(10^{46}\,\mathrm{erg})$ & 1.761 & 0.4577 & 1.179 & 3.847 & 0.669\\
$I_{\rm layer}/I\;(10^{-3})$ & 6.841 & 4.233 & 3.717 & 1.616 & 0.543\\
$\langle v_s\rangle/c$ & 0.01666 & 0.01154 & 0.02079 & 1.444 & 1.248\\
 \hline
 \hline
\end{tabular*}
\end{table*}
\begin{figure*}[ht]
\centering
\includegraphics[width=6.8in]{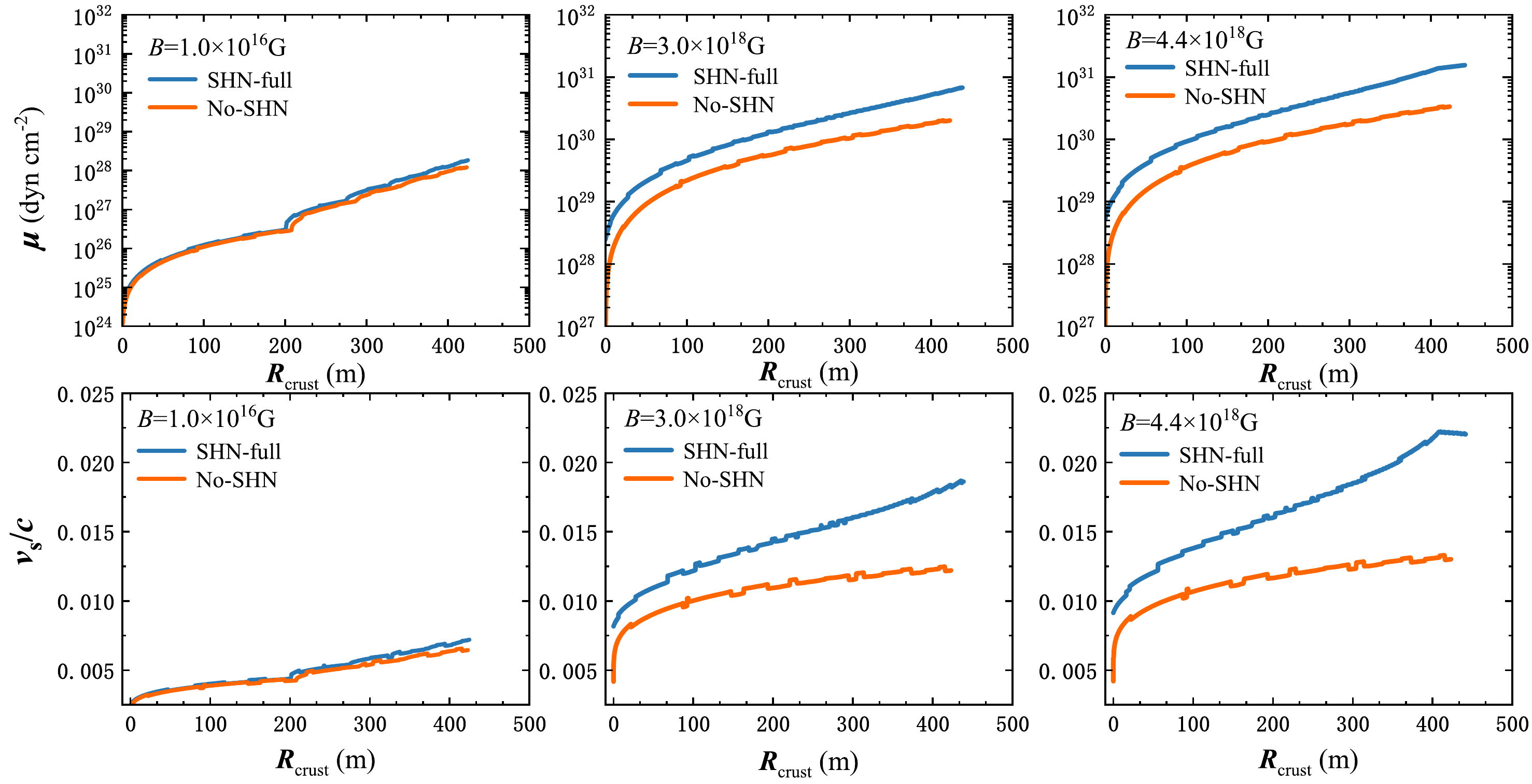}
\caption{Shear modulus $\mu$ (upper row) and normalized shear speed $v_s/c$ (lower
row) versus inward depth $R_{\rm crust}=R-r$. Columns show $B=1.0\times10^{16}$,
$3.0\times10^{18}$, and $4.4\times10^{18}\,\mathrm{G}$ from left to right.
Blue and orange curves denote the SHN-full model and No-SHN reference. }
\label{fig:elastic_profiles}
\end{figure*}

The mechanism underlying SHN formation is elucidated by the competition between lattice binding and nuclear Coulomb repulsion, quantified by the parameter $\chi$ in Fig.~\ref{fig:lattice_competition}. The effective Coulomb coefficient in the Gibbs energy
 is $a_c(1-\chi)$, where $\chi\propto n_b^{1/3}$ according to Eq.~(\ref{eq:chi}). At $1.0\times10^{16}\,\mathrm{G}$ the SHN-full sequence ends at
$\chi\simeq0.24$, whereas at $4.4\times10^{18}\,\mathrm{G}$ it reaches
$\chi\simeq1.08$. As $\chi$ approaches unity, the lattice binding energy rapidly offsets the nuclear Coulomb repulsion, thereby favoring larger nuclear charges and the SHN formation. This behavior supports the lattice-driven mechanism identified in Ref.~\cite{Basilico2025} and connects it to the emergence of the SHN layer.

The pressure--field maps in Fig.~\ref{fig:charge_map} show how this competition shapes the proton number $Z$ of the equilibrium nucleus. At high magnetic fields, SHN-full favors nuclei with larger $Z$ than No-SHN at the same pressure near neutron drip. Neutron drip itself also occurs at a higher pressure in SHN-full. Fig.~\ref{fig:shn_domain} identifies the region in which the equilibrium nuclei satisfy the SHN criterion $Z\geq104$. An SHN layer first appears at $B\simeq2.364\times10^{18}\,\mathrm{G}$, where it occupies the innermost $14.3\,\mathrm{m}$ of the outer crust. At the highest field considered $B=4.4\times10^{18}\,\mathrm{G}$, the layer reaches a thickness of $130.35\,\mathrm{m}$. At this same field, the total outer crust thickness is $441.7\,\mathrm{m}$ in SHN-full and $423.2\,\mathrm{m}$ in No-SHN reference (See Table~\ref{tab:budget_comparison}). Thus, of the $130.35\,\mathrm{m}$ thick SHN layer, approximately $112\,\mathrm{m}$ lies
at depths occupied by ordinary nuclei in the No-SHN reference model. We next compare the shear modulus at these depths to quantify how the change in equilibrium composition affects the local resistance to shear and elastic energy capacity.
\begin{figure*}
\centering
\includegraphics[width=6.8in]{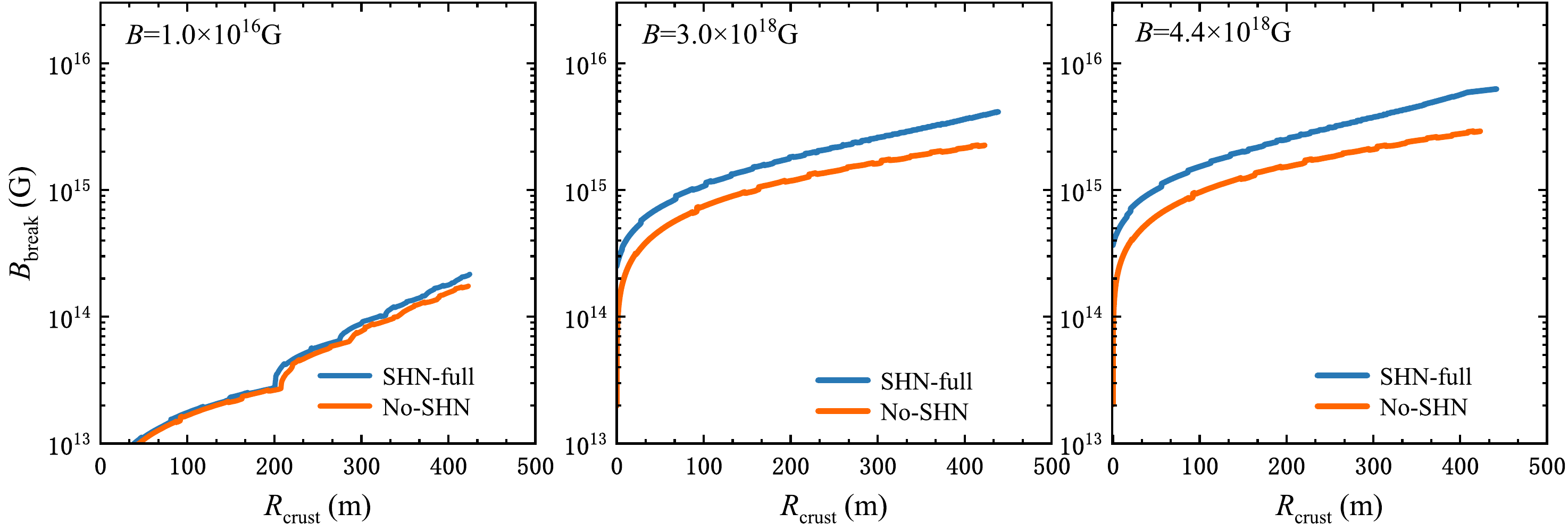}
\caption{Equivalent magnetic failure scale $B_{\rm break}=(8\pi\mu u_{\rm
break})^{1/2}$ versus inward depth for $u_{\rm break}=0.1$. Panels show
$B=1.0\times10^{16}$, $3.0\times10^{18}$, and $4.4\times10^{18}\,\mathrm{G}$ from
left to right. Blue and orange curves denote the SHN-full model and No-SHN
reference. The quantity $B_{\rm break}$ expresses the failure stress in
magnetic-field units and is distinct from the background field $B$.}
\label{fig:failure_stress}
\end{figure*}
\begin{figure*}
\centering
\includegraphics[width=6.8in]{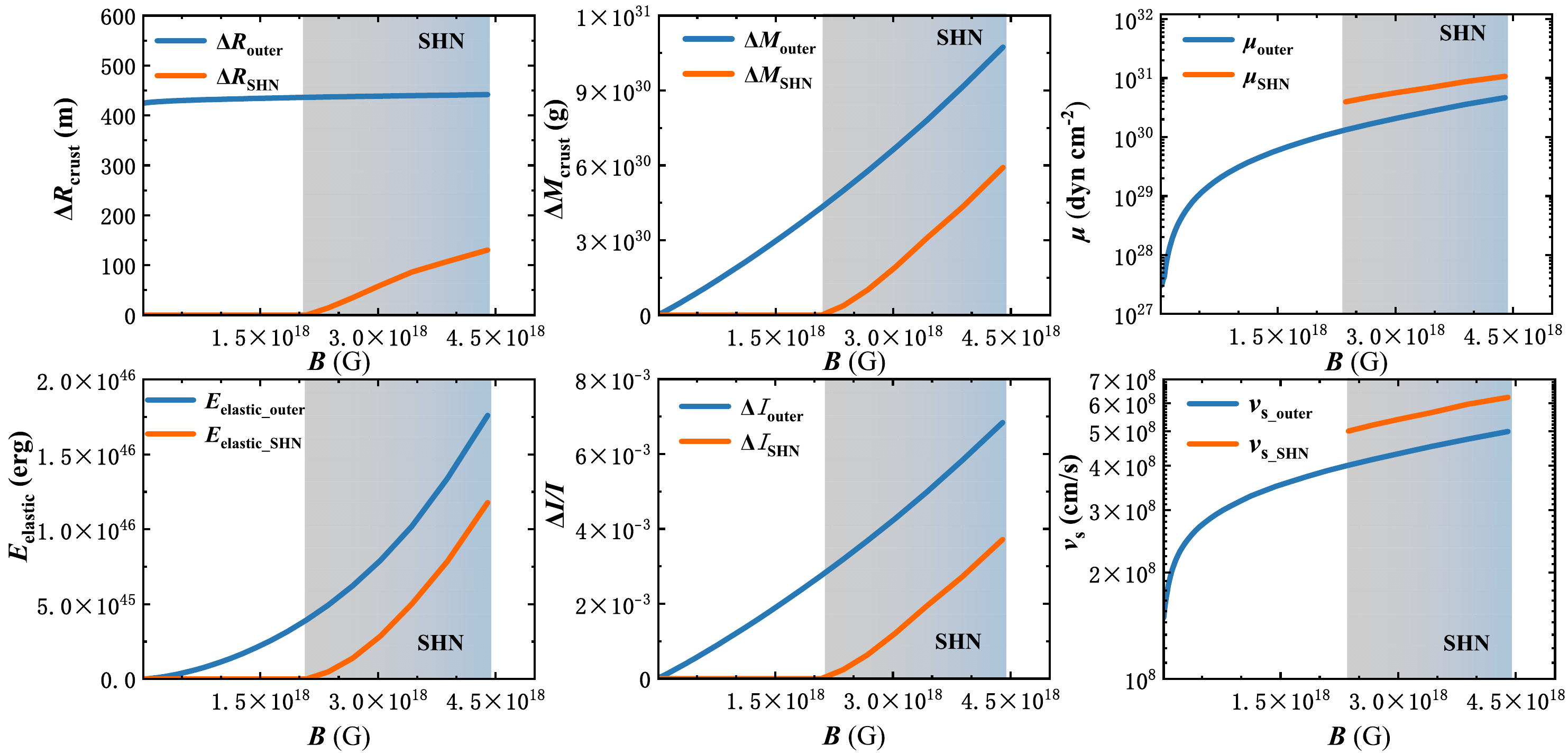}
\caption{Outer crust and its corresponding SHN layer properties versus magnetic field for
$M=1.4M_\odot$ and $R=12\,\mathrm{km}$. The upper row shows thickness, mass,
and mean shear modulus from left to right. The lower row shows
elastic energy capacity, moment of inertia fraction, and mean shear speed.
Blue curves describe the SHN-full outer crust, and orange curves describe its
SHN subset. Shading marks fields containing SHN region.}
\label{fig:integrated_properties}
\end{figure*}

\subsection{Elastic properties of the SHN layer}
\label{sec:integrated}

Fig.~\ref{fig:elastic_profiles} shows how the composition changes
translate into local elastic properties. The SHN-full and No-SHN reference are close at $1.0\times10^{16}\,\mathrm{G}$ but separate substantially
at the two higher fields, especially in the deep outer crust. At highest field $4.4\times10^{18}\,\mathrm{G}$, the depth-average shear modulus of the SHN layer is $10.67\times10^{30}\,\mathrm{dyn\,cm^{-2}}$, about five times the mean in the overlying ordinary nucleus layers of the same SHN-full model. The shear speed, $v_s=(\mu/\rho_{\rm eff})^{1/2}$, reaches $0.022c$ near neutron drip in SHN-full, compared with $0.013c$ at the base of the No-SHN outer crust. The larger modulus $\mu$ and shear speed $v_s$ therefore identify the SHN layer as a stiff region in which shear waves travel faster.

For a given breaking strain $u_{\rm break}$, the larger shear modulus allows the SHN layer to sustain a greater shear stress before failure $\sigma_{\rm break}=\mu u_{\rm break}$. Fig.~\ref{fig:failure_stress} expresses this stress in terms of an equivalent magnetic field $B_{\rm break}$, defined by $B_{\rm break}^2/(8\pi)=\sigma_{\rm break}$.
For $u_{\rm break}=0.1$, $B_{\rm break}$ spans from
$3.9\times10^{15}\,\mathrm{G}$ to $6.3\times10^{15}\,\mathrm{G}$ within the
highest field SHN layer.  The systematically higher $B_{\rm break}$ values reflect the greater shear stress that the SHN layer can sustain before failure relative to the No-SHN reference model. For crustquake applications, $B_{\rm break}$ provides an equivalent magnetic field measure of the local elastic failure threshold.

At fixed strain, the elastic energy stored in each shell is proportional to its shear modulus and volume. Across the magnetic field range shown in Fig.~\ref{fig:integrated_properties}, the outer crust thickness in the SHN-full model increases modestly from $425\,\mathrm{m}$ to $441.7\,\mathrm{m}$, while its elastic energy capacity rises from $1.08\times10^{43}\,\mathrm{erg}$ to $1.761\times10^{46}\,\mathrm{erg}$. At the highest field, the SHN layer occupies $29.5\%$ of the outer crust thickness but accounts for $66.9\%$ of its elastic energy capacity, contributing $E_{\rm SHN}=1.179\times10^{46}\,\mathrm{erg}$ to the total $E_{\rm outer}=1.761\times10^{46}\,\mathrm{erg}$ (See Table~\ref{tab:budget_comparison} for details), which constitutes an available elastic reservoir at an energy scale relevant to magnetar flares. As Table~\ref{tab:budget_comparison} shows, the SHN layer also accounts for $54.3\%$ of the outer crust moment of inertia, corresponding to a fraction $I_{\rm SHN}/I=3.717\times10^{-3}$.  For illustration, a fractional change $\eta_I$ of
$10^{-3}$ in the layer inertia, Eq.~(\ref{eq:timing}) would produce
$|\Delta\nu/\nu|\simeq3.717\times10^{-6}$ at fixed total stellar angular
momentum. The SHN layer therefore provides a substantial structural coefficient for crustquake-induced spin frequency change. Although it is unlikely to serve as the dominant angular momentum reservoir for typical large pulsar glitches, its share of the stellar moment of inertia helps set the scale of the spin response to a magnetar crustquake.

A comparison of the whole outer crust in the two models at
$4.4\times10^{18}\,\mathrm{G}$ shows that SHN-full crust is only $4.4\%$
thicker than its No-SHN counterpart, whereas its shear modulus is larger by a factor of $3.704$. At the same breaking strain, its elastic energy capacity is larger by a factor of $3.847$, indicating that enhanced rigidity accounts for most of this increase. The corresponding outer crust moment of inertia, by comparison, increases by a smaller factor of $1.616$. The greater increase in rigidity than in inertia suggest that the SHN layer may raise the fundamental torsional oscillation mode frequencies. Quantifying the relative frequency shift requires solving torsional mode eigenvalue problem with the radial profiles of shear modulus and effective inertial density in each model.
\begin{figure*}[h]
\centering
\includegraphics[width=6.8in]{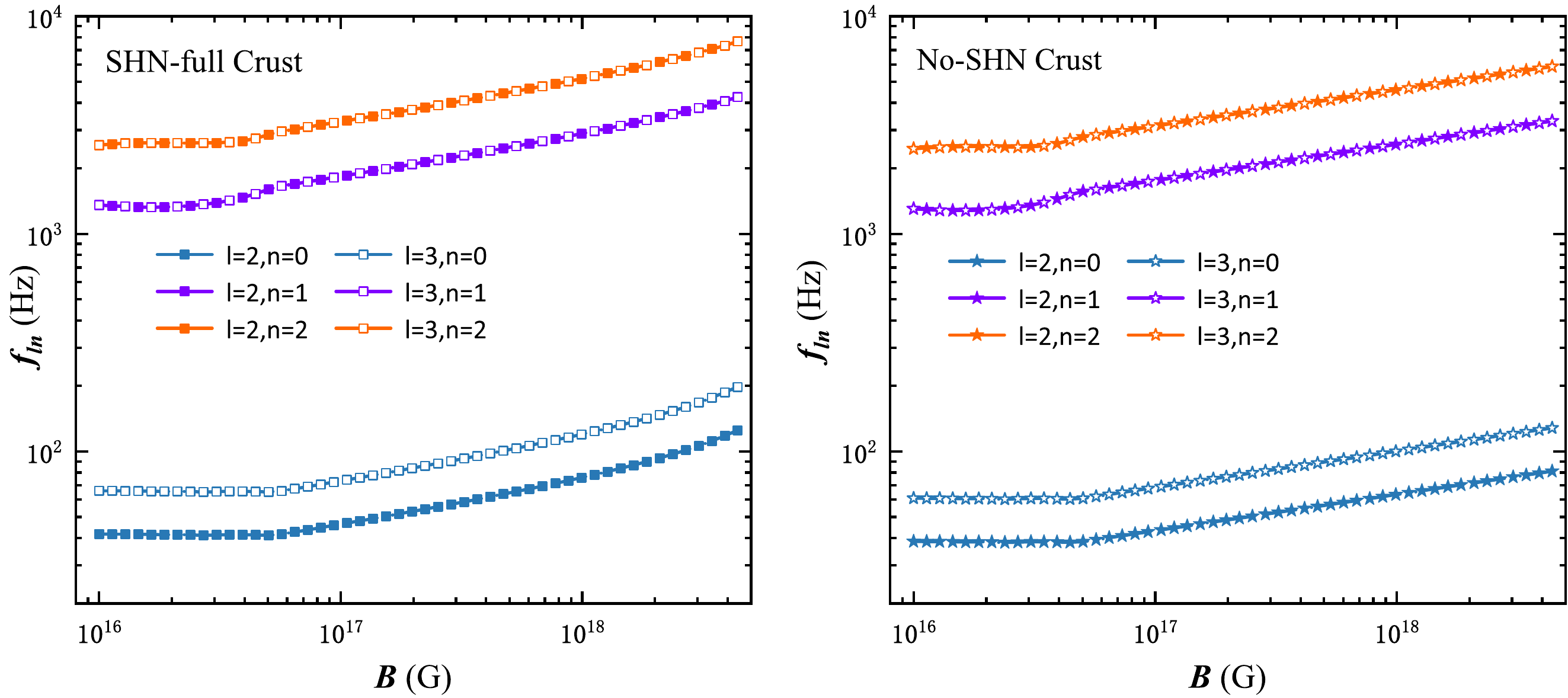}
\caption{Frequencies $f_{\ell n}$ of torsional modes confined to the outer crust
as functions of magnetic field for SHN-full (left) and No-SHN reference (right). Blue, purple, and orange curves
denote $n=0$, 1, and 2. Filled and open symbols denote $\ell=2$ and 3.
Frequencies refer to an observer at infinity. The purely elastic Cowling
calculation imposes zero traction at the surface and at neutron drip.}
\label{fig:torsional_spectrum}
\end{figure*}
\begin{figure}[h]
\centering
\includegraphics[width=3.3in]{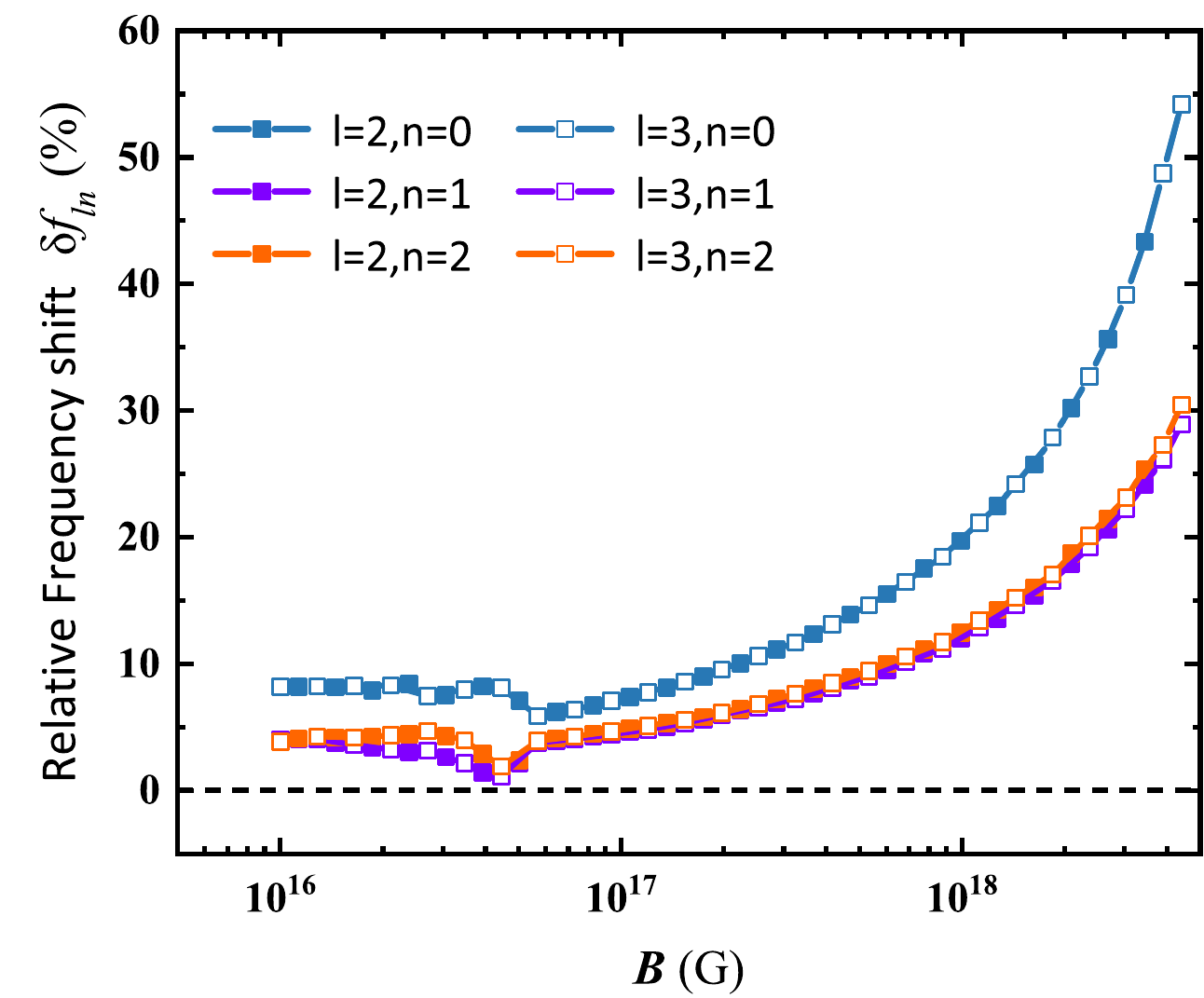}
\caption{Relative frequency shifts $\delta f_{\ell n}=(f_{\ell n}^{\rm full}-f_{\ell
n}^{\rm ref})/f_{\ell n}^{\rm ref}\times100\%$ between SHN-full and
No-SHN reference at the same $B$, $M$, and $R$. Blue, purple, and orange
curves denote $n=0$, 1, and 2. Filled and open squares denote $\ell=2$ and
3. The horizontal line marks zero shift.}
\label{fig:frequency_shifts}
\end{figure}

\subsection{Torsional oscillations and relative frequency shifts}
\label{sec:torsional}
We now determine the torsional frequency differences between the
SHN-full sequence and the No-SHN reference, and relate them to the
crust  elastic properties. The comparison uses the same $B$, $M$,
and $R$ , as shown in Fig.~\ref{fig:torsional_spectrum}. We label each mode by the angular
index $\ell$ and radial overtone number $n$, with $n=0$
denoting the fundamental. The frequencies are obtained
in the relativistic Cowling approximation for an elastic
region extending from the surface to neutron drip, with
vanishing traction at both boundaries.

The fundamentals vary slowly at the lowest magnetic fields and
increase markedly along the high magnetic fields. At
$B=4.4\times10^{18}\,\mathrm{G}$, the SHN-full model gives
$f_{20}=125.10$ Hz and $f_{30}=197.82\,\mathrm{Hz}$,
compared with $81.13\,\mathrm{Hz}$ and $128.28$ Hz in the No-SHN
reference. The first two radial overtones
lie in the kilohertz range and also move upward. For
$\ell=2$, their highest field frequencies are approximately
$4.25\,\mathrm{kHz}$ and $7.67\,\mathrm{kHz}$ in the SHN-full,
compared with $3.30\,\mathrm{kHz}$ and $5.88\,\mathrm{kHz}$ in the No-SHN reference. The fundamental frequencies depend appreciably
on $\ell$, while the overtone frequencies for $\ell=2$
and $3$ nearly coincide.
\begin{table}[p]
\setlength{\tabcolsep}{3pt}
\setlength{\extrarowheight}{0pt}
\renewcommand{\arraystretch}{0.97}
\small
\caption{Summary of composition, SHN layer contributions, and torsional oscillation frequency shifts across
all 50 calculated fields spaced from $1.0\times10^{16}\,\mathrm{G}$ to $4.4\times10^{18}\,\mathrm{G}$. The dagger marks the magnetic field at which SHN composition first appears, while the preceding rows correspond to field strengths that no SHN are present. $\mathcal A_E=E_{{\rm
el},{\rm outer}}^{\rm full}/ E_{{\rm el},{\rm outer}}^{\rm ref}$ compares
whole outer crust capacities, and $\delta f_{2n}$ gives the
frequency shift relative to No-SHN (See Eq.~(\ref{eq:frequency_shift})). Zeros in the columns indicate that no SHN layer
is present. Both models have $M=1.4M_\odot$ and $R=12\,\mathrm{km}$, with
$u_{\rm break}=0.1$. Energy and inertia follow
the conventions in Table~\ref{tab:budget_comparison}.}
\label{tab:field_summary}
\centering
\begin{tabular*}{\linewidth}{@{\extracolsep{\fill}}ccccccccc@{}}
\hline
\hline
$B$ & $Z_{\max}$
 & $\frac{\Delta R_{\rm SHN}}{\Delta R_{\rm outer}}$
 & $\frac{E_{\rm SHN}}{E_{\rm outer}}$
 & $ I_{\rm SHN}/I$ & $\mathcal A_E$
 & $\delta f_{20}$ & $\delta f_{21}$ & $\delta f_{22}$\\
$(10^{18}\,\mathrm{G})$ & & $(\%)$ & $(\%)$ & $(10^{-3})$& &
$(\%)$ & $(\%)$ & $(\%)$\\
\hline
0.010 & 48 & 0 & 0 & 0 & 1.384 & 8.2 & 4.0 & 3.9\\
0.011 & 48 & 0 & 0 & 0 & 1.380 & 8.2 & 4.0 & 4.1\\
0.013 & 48 & 0 & 0 & 0 & 1.379 & 8.2 & 4.1 & 4.3\\
0.015  & 48 & 0 & 0 & 0 & 1.375 & 8.1 & 3.8 & 4.2\\
0.016  & 48 & 0 & 0 & 0 & 1.381 & 8.3 & 3.6 & 4.2\\
0.019  & 48 & 0 & 0 & 0 & 1.354 & 7.9 & 3.4 & 4.3\\
0.021 & 48 & 0 & 0 & 0 & 1.375 & 8.3 & 3.2 & 4.4\\
0.024 & 48 & 0 & 0 & 0 & 1.378 & 8.4 & 3.0 & 4.4\\
0.027 & 48 & 0 & 0 & 0 & 1.322 & 7.5 & 3.2 & 4.7\\
0.031 & 48 & 0 & 0 & 0 & 1.327 & 7.5 & 2.6 & 4.3\\
0.035 & 48 & 0 & 0 & 0 & 1.347 & 8.0 & 2.2 & 4.0\\
0.039 & 48 & 0 & 0 & 0 & 1.358 & 8.2 & 1.4 & 2.9\\
0.044 & 50 & 0 & 0 & 0 & 1.349 & 8.1 & 1.1 & 1.9\\
0.050 & 48 & 0 & 0 & 0 & 1.285 & 7.1 & 2.2 & 2.4\\
0.057 & 48 & 0 & 0 & 0 & 1.212 & 5.9 & 3.8 & 3.9\\
0.064 & 48 & 0 & 0 & 0 & 1.224 & 6.2 & 3.9 & 4.1\\
0.073 & 48 & 0 & 0 & 0 & 1.233 & 6.4 & 4.1 & 4.3\\
0.083 & 48 & 0 & 0 & 0 & 1.246 & 6.7 & 4.3 & 4.5\\
0.094 & 50 & 0 & 0 & 0 & 1.259 & 7.1 & 4.4 & 4.7\\
0.106 & 50 & 0 & 0 & 0 & 1.272 & 7.4 & 4.6 & 4.9\\
0.120 & 50 & 0 & 0 & 0 & 1.286 & 7.8 & 4.8 & 5.1\\
0.136 & 50 & 0 & 0 & 0 & 1.301 & 8.1 & 5.0 & 5.3\\
0.154 & 52 & 0 & 0 & 0 & 1.318 & 8.6 & 5.3 & 5.6\\
0.174 & 52 & 0 & 0 & 0 & 1.336 & 9.0 & 5.6 & 5.8\\
0.197 & 54 & 0 & 0 & 0 & 1.357 & 9.6 & 6.0 & 6.1\\
0.223 & 54 & 0 & 0 & 0 & 1.376 & 10.0 & 6.3 & 6.5\\
0.253 & 56 & 0 & 0 & 0 & 1.400 & 10.6 & 6.6 & 6.9\\
0.286 & 56 & 0 & 0 & 0 & 1.422 & 11.2 & 6.9 & 7.2\\
0.324 & 56 & 0 & 0 & 0 & 1.445 & 11.7 & 7.2 & 7.6\\
0.367 & 58 & 0 & 0 & 0 & 1.473 & 12.4 & 7.6 & 8.0\\
0.415 & 60 & 0 & 0 & 0 & 1.504 & 13.1 & 8.1 & 8.5\\
0.470 & 62 & 0 & 0 & 0 & 1.537 & 13.9 & 8.7 & 9.0\\
0.533 & 62 & 0 & 0 & 0 & 1.570 & 14.6 & 9.0 & 9.5\\
0.603 & 64 & 0 & 0 & 0 & 1.609 & 15.5 & 9.5 & 10.0\\
0.683 & 66 & 0 & 0 & 0 & 1.621 & 16.5 & 10.1 & 10.6\\
0.773 & 68 & 0 & 0 & 0 & 1.639 & 17.5 & 10.8 & 11.2\\
0.875 & 70 & 0 & 0 & 0 & 1.644 & 18.5 & 11.2 & 11.7\\
0.991 & 72 & 0 & 0 & 0 & 1.692 & 19.7 & 12.0 & 12.5\\
1.122 & 78 & 0 & 0 & 0 & 1.738 & 20.2 & 12.9 & 13.4\\
1.270 & 80 & 0 & 0 & 0 & 1.763 & 21.5 & 13.6 & 14.3\\
1.439 & 84 & 0 & 0 & 0 & 1.811 & 22.2 & 13.6 & 14.9\\
1.629 & 88 & 0 & 0 & 0 & 1.880 & 24.8 & 14.4 & 15.0\\
1.844 & 96 & 0 & 0 & 0 & 1.907 & 26.9 & 15.6 & 16.1\\
2.088 & 100 & 0 & 0 & 0 & 1.929 & 28.2 & 16.9 & 17.7\\
\hline
$2.364^{\dagger}$ & 104 & 3.3 & 9.6 & 0.2353 & 2.468 & 32.7 & 19.2 & 20.1\\
2.677 & 120 & 7.9 & 22.3 & 0.6355 & 2.637 & 35.7 & 20.6 & 21.4\\
3.031 & 134 & 13.6 & 36.2 & 1.212 & 2.843 & 39.2 & 22.3 & 23.2\\
3.432 & 156 & 19.6 & 49.1 & 1.940 & 3.103 & 43.3 & 24.2 & 25.4\\
3.886 & 180 & 24.4 & 58.7 & 2.721 & 3.454 & 48.8 & 26.2 & 27.3\\
4.400 & 180 & 29.5 & 66.9 & 3.717 & 3.847 & 54.2 & 28.9 & 30.5\\
\hline
\hline
\end{tabular*}
\end{table}

Fig.~\ref{fig:frequency_shifts} compares the two spectra through the relative
frequency shift defined in Eq.~(\ref{eq:frequency_shift}). At the largest
field, the fundamental shifts reach approximately $54.2\%$,
whereas the first and second overtones shift by about
$28.9\%$ and $30.5\%$. The relative shifts for $\ell=2$
and $3$ are nearly coincident at fixed $n$, indicating
that the radial order is the main discriminator of their
fractional response in these models.

%The difference is
%consistent with the distinct dependence of angular shear
%motion and radial overtones on the stratified elastic
%profile. The nonzero shifts at lower fields also show
%that the full--reference difference includes lattice-induced
%changes below the SHN threshold. The high-field results
%establish a large elastic frequency response of the
%SHN layer and provide input for connecting
%composition to magnetar seismology.

To interpret these frequency shifts, we express the squared frequency as the ratio of the elastic restoring contribution to the effective inertia. Multiplying
Eq.~(\ref{eq:torsional}) by $Y$ and integrating with zero boundary
traction yields the Rayleigh quotient
\begin{equation}
 \omega^2=
 \frac{\displaystyle\int_{r_{\rm d}}^R
       \left[S(Y')^2+QY^2\right]dr}
      {\displaystyle\int_{r_{\rm d}}^R WY^2dr}.
 \label{eq:rayleigh_results}
\end{equation}
The terms $S(Y')^2$ and $QY^2$ describe radial and angular shear contributions, respectively, while $WY^2$ weights the inertia. For the fundamental,
$Y$ varies little across the outer crust, making the radial term
small. Angular shear therefore dominates the restoring force.
Treating the metric factors as constant across the thin outer crust
and taking $\rho_{\rm eff}\simeq\rho$, we obtain
\begin{equation}
 \omega_{\ell0}^2\simeq
 \frac{4(\ell-1)(\ell+2)e^{2\Phi_*}}{3u_{\rm break}^2}
 \frac{E_{{\rm el},{\rm outer}}}{I_{\rm outer}},
 \label{eq:capacity_frequency}
\end{equation}
where $\Phi_*$ is a representative metric potential, and the energy
capacity $E_{{\rm el},{\rm outer}}$ and inertia $I_{\rm outer}$ refer to the whole outer crust. This relation
connects the integrated elastic properties to the fundamental mode
frequencies.

At the highest magnetic field, the SHN-full model has $3.847$ times the elastic energy capacity
and $1.616$ times the outer crust inertia of No-SHN
(See Table~\ref{tab:budget_comparison}). Equation~(\ref{eq:capacity_frequency}) therefore predicts
$f_{20}^{\rm full}/f_{20}^{\rm ref}\simeq
\sqrt{3.847/1.616}=1.543$, in close agreement with the numerical value of $1.542$.
The fundamental mode frequency therefore rises because the angular restoring force
increases more than the inertia. The angular factor in Eq.~(\ref{eq:capacity_frequency}) also explains the leading dependence on $\ell$ and the approximate $\ell$ independence of the SHN-full to No-SHN  frequency ratio.

The Rayleigh quotient also identifies the SHN layer role within
SHN-full model. A constant $Y$ approximation reproduces $f_{20}$ to within $0.02\%$ in
both models at the highest field. In this approximation, the SHN layer
contributes $66.9\%$ of the angular restoring term $\int Q\,dr$ and
$54.6\%$ of the mode inertia $\int W\,dr$ in the constant-Y approximation. Thus, the innermost
$130.35\,\mathrm{m}$, corresponding to only $29.5\%$ of the outer crust thickness,
provides most of the angular restoring contribution to the fundamental mode.

Table~\ref{tab:field_summary} extends this comparison to all 50 magnetic field strengths, summarizing the composition, SHN layer contributions, and frequency shifts.
Across the six magnetic field strengths at which SHN are present, the SHN layer share of the elastic energy capacity increases from $9.6\%$ to $66.9\%$ and consistently exceeds its share of the outer crust thickness. Over the same magnetic field strengths, the quadrupolar fundamental mode frequency enhancement relative to No-SHN increases from  $32.7\%$ to $54.2\%$.

The outer crust containing SHN layer thus store a larger elastic energy capacity and support higher torsional mode frequencies, with the largest fractional frequency enhancement in the fundamental mode. The resulting rigidity
and inertia profiles can serve as input for magnetar oscillation
models, allowing future studies to test whether these composition dependent frequency shifts persist when magnetic stresses couple the crust to the core.

\section{Summary}
\label{sec:summary}
A SHN layer leaves a substantial elastic and torsional frequency
imprint in the strong magnetic field NS outer crust models studied here. At the strongest
field considered, the deep SHN layer accounts for most of the elastic energy
capacity, and the associated SHN
composition produce large shifts in the confined
torsional oscillation spectrum.

For $M=1.4M_\odot$, $R=12\,\mathrm{km}$ and
$B=4.4\times10^{18}\,\mathrm{G}$, the SHN layer shares $130.35\,\mathrm{m}$ thick with $1.179\times10^{46}\,\mathrm{erg}$ elastic energy, which occupies about $29.5\%$
of the outer crust thickness but contains $66.9\%$ of its elastic energy
capacity. Relative to the No-SHN reference model, the whole outer crust in SHN-full is only $4.4\%$ thicker yet can store $3.847$ times as much elastic energy, and its local failure stress corresponds to an equivalent magnetic field up to $6.3\times10^{15}\,\mathrm{G}$. Moreover, the SHN layer also contributes a fraction of approximately $I_{\rm SHN}/I=3.72\times10^{-3}$ of stellar moment of inertia, providing a substantial structural coefficient scale
for magnetar crustquake induced spin frequency change. These quantitative differences characterize the SHN layer as a stiff elastic band that can modify crustquake conditions.

In addition, the crust confined torsional fundamental increases from approximately $f_{20}=81.13\,\mathrm{Hz}$ and $f_{30}=128.28\,\mathrm{Hz}$  in the No-SHN reference to 125.10 $\mathrm{Hz}$ and 197.82 $\mathrm{Hz}$ in the full-SHN model,
respectively. Both frequencies give by approximately 54.2\% relative enhancement, with these largest fractional frequency enhancements mainly imprint in the fundamental oscillation mode. These frequency shifts represent a potential seismic signature of the altered crustal composition.

Nevertheless, our results indicate that a magnetically induced SHN layer is not merely a nuclear composition curiosity. It can act as a mechanically stiff band in the outer crust, enhancing the elastic energy, modifying crustquake conditions, contributing a non-negligible moment of inertia, and shifting torsional frequencies into a different seismic range.

\acknowledgments
This work is supported by National Natural Science Foundation of China (No.12405163, No.12535009) and National Key R\&D Program of China (Contracts No. 2023YFA1606503)

\bibliography{reference}



\end{document}